\documentclass[journal,twocolumn,10pt]{IEEEtran}
\usepackage{amsmath,amssymb,bm}
\usepackage{graphicx}
\usepackage{booktabs,array,multirow}
\usepackage{cite,url}
\usepackage{algorithm,algpseudocode}
\usepackage{stfloats}
\usepackage{makecell}

\begin{document}
	
	\title{Stateful Layered Decoder for Short-Block LDPC Codes with Conditional Dual-Basis Postprocessing}
	
	\author{Shuntian~Tang, Zesong~Fei,~\IEEEmembership{Senior~Member,~IEEE}, Xinyi~Wang,~\IEEEmembership{Member,~IEEE},\\  Jingxuan~Huang,~\IEEEmembership{Member,~IEEE}, Hua~Dang
		
		\thanks{Shuntian Tang, Zesong Fei, Xinyi Wang, and Jingxuan Huang are with the School of Information and Electronics, Beijing Institute of Technology, Beijing 100081, China (E-mail: tst491961069@163.com, feizesong@bit.edu.cn, wangxinyi@bit.edu.cn, jxhbit@gmail.com).
			
		Hua Dang is with the School of Integrated Circuits and Electronics, Beijing Institute of Technology, Beijing 100081, China (e-mail: danghua@bit.edu.cn).}

	}
	
	\maketitle
	
\begin{abstract}
	Reliable short-block transmission over doubly dispersive channels requires effective receiver processing to exploit the available channel observations and coding constraints. This paper proposes a decoding scheme for short-block 5G New Radio (NR) low-density parity-check (LDPC) codes, combining stateful row-layered normalized min-sum (NMS) decoding with conditional dual-basis list postprocessing. The decoder checks the cyclic redundancy check (CRC) after each iterative decoding round and searches a compact reliability-ordered list for a CRC-compatible candidate when the final decision fails. Furthermore, if the initial list contains no CRC-compatible candidate, the decoder performs a bounded dual-basis expansion to generate additional candidates using final and historical soft reliabilities. The expanded candidates are evaluated against the CRC constraints and their consistency with the original channel observation. The proposed decoder is evaluated with both cascaded linear minimum mean-square error (LMMSE) detection and iterative detection and decoding (IDD) based on soft parallel interference cancellation (PIC). AFDM and OFDM are considered under a common NR base graph 2 (BG2) coding and rate-matching framework. Simulation results show that the proposed decoder reduces the block error rate (BLER) in all cases. In particular, the improvement is more pronounced for OFDM, narrowing or reversing some performance gaps observed with conventional flooding decoding. These results demonstrate the effectiveness of conditional list postprocessing for short-block LDPC decoding and reveal the interaction between decoder design, detection architecture, and waveform characteristics.
\end{abstract}
	
	
	\section{Introduction}
	
\IEEEPARstart{R}{eliable} communication over doubly dispersive channels is an important requirement for high-mobility applications such as high-speed
railways, unmanned aerial vehicles (UAVs), and satellite
links~\cite{Saad2020NET,Seong2025TSP}.
In such environments, multipath propagation and rapid channel variation introduce both delay and Doppler spreads, making reliable signal detection and decoding challenging.
Orthogonal frequency division multiplexing (OFDM) handles
frequency selectivity efficiently, but Doppler-induced
intercarrier interference (ICI) can compromise subcarrier
orthogonality and degrade its performance.
Affine frequency division multiplexing (AFDM), a chirp-based multicarrier waveform employing the discrete affine Fourier transform (DAFT), has been developed to exploit the delay-Doppler structure of doubly dispersive channels~\cite{Bemani2023TWC}. These two waveforms provide different approaches to multicarrier transmission under high mobility, but their practical reliability also depends on the coding and receiver processing applied after waveform demodulation.

Research on AFDM has addressed its channel characteristics, waveform design, and receiver processing.
Bemani \emph{et al.} established the input-output relation of AFDM 
and derived conditions for exploiting multipath
diversity, together with
detection and embedded-pilot based channel estimation
methods~\cite{Bemani2023TWC}.
Li \emph{et al.} investigated chirp
parameter selection under minimum mean-square
error (MMSE) equalization to mitigate performance
degradation~\cite{Li2025TCom}.
Tao \emph{et al.} investigated index modulation with transmit
diversity, deriving diversity conditions and
low-complexity detection methods for integer and fractional Doppler
channels~\cite{Tao2025JSAC}.
For integrated sensing and communication (ISAC),
Bemani \emph{et al.} showed how the AFDM frame or its pilot
component can support delay-Doppler
estimation~\cite{Bemani2024WCL}. To reduce receiver complexity, Tang \emph{et al.} proposed
a downlink transmission framework based on symbol-level
precoding (SLP) that shifts channel-dependent processing
from user terminals to the base station (BS), enabling
direct symbol detection without receiver-side channel
estimation or equalization~\cite{Tang2026TWC}. 
These developments have established AFDM as a promising waveform for doubly dispersive channels. However, its performance in practical coded transmissions depends on how the effective channel is processed by the receiver and how the resulting soft information is exploited by the channel decoder.

Several studies have incorporated channel coding and iterative receiver processing into AFDM systems.
Luo \emph{et al.} combined AFDM with sparse code multiple
access and 5G New Radio (NR) low-density parity-check (LDPC)
coding, showing the benefits of AFDM modulation in the high-mobility scenarios~\cite{Luo2024AFDMSCMA}.
Furthermore, Luo \emph{et al.}
developed a joint sparse graph for multi-antenna AFDM reception, integrating detection and LDPC decoding into a common receiver structure~\cite{Luo2026TWC}.
Hawkins \emph{et al.} studied iterative investigated iterative soft-MMSE detection
with recursive systematic convolutional coding and its
concatenation with a unity-rate convolutional code,
comparing AFDM, OFDM, and orthogonal time frequency space
(OTFS) modulation~\cite{Hawkins2025OPJVT}.
Although these studies provided important insights for coded
AFDM, the impact of decoder design on the relative performance
of AFDM and OFDM remains insufficiently characterized,
particularly for short NR LDPC blocks.

Short-block transmission places additional demands on channel decoding. Finite-block length theory
characterizes the tradeoff among coding rate, block length,
and error probability~\cite{Polyanskiy2010TIT}.
In this regime, conventional iterative LDPC decoding may terminate without recovering a valid codeword, even when useful reliability information remains in the received block. This motivates the use of receiver-side postprocessing to explore alternative codeword candidates. However, an extensive candidate search can introduce substantial computational cost, especially when applied to every received block. A more practical approach is to invoke additional decoding operations only when conventional decoding fails, while using the soft information already accumulated during decoding to guide a bounded candidate search. The cyclic redundancy check (CRC) and the original channel observation can then provide complementary criteria for accepting recovered candidates.

The receiver architecture also affects the information available to the decoder. In a cascaded receiver, linear minimum mean-square error (LMMSE) detection provides soft information for a single LDPC decoding pass. In contrast, iterative detection and decoding
(IDD) exchanges soft information between the detector and decoder, following the principles of turbo
equalization~\cite{Tuchler2002Turbo}.
Decoder feedback enables the detector to refine its interference estimates, while the updated detector outputs provide new information for subsequent decoding rounds. Consequently, the effectiveness of an improved decoder may differ between cascaded detection and IDD. Evaluating both architectures is therefore important for understanding how decoder design interacts with receiver processing. AFDM and OFDM provide two complementary waveform settings for this evaluation, since their effective channel structures differ over doubly dispersive channels.

In this paper, we propose a receiver-side decoding scheme for short-block NR LDPC transmissions over doubly dispersive channels. The proposed scheme combines stateful row-layered normalized min-sum (NMS) decoding with conditional dual-basis list postprocessing. The decoder checks the CRC after each iterative decoding round and, if the final decision fails, searches a compact reliability-ordered list for a CRC-compatible candidate. If the initial list contains no CRC-compatible candidate, the decoder performs a bounded dual-basis expansion using final and historical soft reliabilities. The expanded candidates are further evaluated against the CRC constraints and their consistency with the original channel observation. The proposed decoder is evaluated with both cascaded LMMSE detection followed by LDPC decoding and IDD based on soft parallel interference cancellation (PIC). AFDM and OFDM are considered under a common NR BG2 coding and rate-matching framework.

	The main contributions are summarized as follows:
	\begin{itemize}
		\item[$\bullet$] We propose a decoding scheme for short-block NR LDPC codes, combining stateful row-layered NMS decoding with conditional dual-basis list postprocessing. The postprocessor first exploits a compact reliability-ordered list and invokes an additional dual-basis expansion only when the initial search fails to produce a CRC-compatible candidate. Final and historical soft reliabilities are used to diversify candidate generation, while CRC constraints and channel-domain acceptance criteria determine the admissibility of the expanded candidates.
		
		\item[$\bullet$] We integrate the proposed decoder into two receiver architectures: cascaded LMMSE detection and IDD with soft PIC. A common evaluation framework is established for AFDM and OFDM using NR BG2 coding, rate matching, and consistent transport-block construction and channel realizations. This enables a controlled comparison of decoder performance across different waveform and receiver configurations.
		
		\item[$\bullet$] We evaluate the proposed scheme over extensive
		combinations of coding configuration, channel profile,
		speed, and root mean square (RMS) delay spread.
		The proposed decoder reduces the SNR requirement for achieving a BLER of $10^{-2}$ in all cases. The results further reveal that the decoder gain depends on both the waveform and receiver architecture. OFDM generally benefits more from the proposed decoder, while the relative AFDM-OFDM performance varies with the MCS and channel profile.
	\end{itemize}
	
		The remainder of this paper is organized as follows. Section~\ref{sec:system_model} presents the waveform, channel, and NR coding chain. Section~\ref{sec:receiver} describes the reference receivers, Section~\ref{sec:opt} develops the optimized decoder, and Section~\ref{sec:sim} reports the link-level results.
		Finally, Section~\ref{sec:conclusion} concludes the paper.
		
	\emph{Notations}: Unless otherwise specified, italic letters
	denote scalars, boldface lowercase and uppercase letters
	denote vectors and matrices, respectively, and calligraphic
	letters denote sets.
	The superscripts $(\cdot)^*$, $(\cdot)^T$, and $(\cdot)^H$
	denote complex conjugation, transpose, and Hermitian
	transpose, respectively.
	The fields of real numbers, complex numbers, and binary
	elements are denoted by $\mathbb R$, $\mathbb C$, and
	$\mathbb F_2$, respectively; arithmetic over $\mathbb F_2$
	is performed modulo two.
	The operators $\operatorname{Re}(\cdot)$ and
	$\operatorname{Im}(\cdot)$ extract the real and imaginary
	parts, respectively, and $\|\cdot\|_2$ denotes the Euclidean
	norm.
	The matrix $\operatorname{diag}(\mathbf a)$ has the entries
	of $\mathbf a$ on its diagonal, and $[\mathbf A]_{i,j}$
	denotes entry $(i,j)$ of $\mathbf A$.
	The symbols $\mathbf I_n$ and $\mathbf 0$ denote the
	$n\times n$ identity matrix and an all-zero vector or matrix
	of appropriate dimensions, respectively.
	The expectation operator is denoted by $\mathbb E[\cdot]$,
	and $\mathcal{CN}(\boldsymbol\mu,\boldsymbol\Sigma)$ denotes
	a proper complex Gaussian distribution with mean
	$\boldsymbol\mu$ and covariance $\boldsymbol\Sigma$.
	The notation $\langle k\rangle_N$ denotes $k$ modulo $N$ and $\lceil\cdot\rceil$
	denotes the ceiling operation.
	Throughout, positive log-likelihood ratios (LLRs) favor bit zero.
	\section{System and Coding Model}
	\label{sec:system_model}
	This section establishes a common signal and coding framework for AFDM and OFDM transmissions. The two waveforms use the same channel model, NR coding procedures, and quadrature amplitude modulation (QAM) mapping, while differing in their modulation transforms.
	\subsection{AFDM and OFDM Signal Model}
	\label{sec:afdm}
	
	Let $\mathbf x\in\mathbb C^N$ denote a block of
	unit-average-energy QAM
	symbols. The unitary \(N\)-point discrete Fourier transform (DFT) matrix is defined as \([\mathbf F]_{k,n}=N^{-1/2}e^{-j2\pi kn/N}\). For AFDM, define the chirp matrix \(\bm\Lambda_c=\operatorname{diag}(e^{-j2\pi cn^2})_{n=0}^{N-1}\), and the DAFT is then \(\mathbf T_{\mathrm A}=\bm\Lambda_{c_2}\mathbf F\bm\Lambda_{c_1}\)~\cite{Bemani2023TWC}. The AFDM transmitter applies the inverse DAFT to obtain \(\mathbf s=\mathbf T_{\mathrm A}^{H}\mathbf x\), whose $n$-th sample is
	\begin{equation}
		s[n]=\frac{1}{\sqrt{N}}\sum_{m=0}^{N-1}
		x[m]e^{j2\pi(c_1 n^2+mn/N+c_2m^2)} .
		\label{eq:afdm_samples}
	\end{equation}
	A chirp-periodic prefix (CPP) of \(L_{c}\) samples is prepended to the transmitted block. From \eqref{eq:afdm_samples}, the extended samples satisfy \(s[n]=s[n+N]e^{-j2\pi c_1(N^2+2Nn)}\) for \(n=-L_{c},\ldots,-1\). For even \(N\) and integer \(2Nc_1\), this phase factor is one, yielding the cyclic prefix (CP) used in this study.
	
	Let \(s(t)\) denote the continuous-time baseband transmit signal including the prefix. The subcarrier spacing is \(\Delta f\), the sampling interval is \(T_s=(N\Delta f)^{-1}\), and the useful block duration is \(T=NT_s\). The received baseband signal over a channel with $P$ propagation paths is modeled as
	\begin{equation}
		r(t)=\sum_{p=0}^{P-1}h_p e^{-j2\pi f_pt}s(t-\tau_p)+w(t),
		\quad -T_p\le t<T,
		\label{eq:continuous_channel}
	\end{equation}
	where $h_p$, $\tau_p$, and $f_p$ denote the complex gain, delay, and Doppler frequency of path $p$, respectively, and $w(t)$ is additive white Gaussian noise (AWGN). The prefix duration $T_p=L_cT_s$ is selected to satisfy $T_p\geq\max_p\tau_p$.
	
	After sampling at interval \(T_s\) and removing the prefix, the received block is \(\mathbf r=[r(0),r(T_s),\ldots,r((N-1)T_s)]^T\). 
	The corresponding time-domain channel matrix is \(\mathbf H_t=\sum_{p=0}^{P-1} h_p\mathbf D(f_p)\mathbf B(\tau_p)\), where~\cite{Luo2026TCom}
	\begin{align}
		\mathbf B(\tau)
		&=\mathbf F^H\operatorname{diag}\!\left(e^{-j2\pi k\Delta f\tau}\right)
		\mathbf F, \label{eq:fractional_delay}\\
		\mathbf D(f)
		&=\operatorname{diag}\!\left(e^{-j2\pi fnT_s}\right)_{n=0}^{N-1}.
	\end{align}
	The received block is therefore expressed as
	\begin{equation}
		\mathbf{r}=\mathbf{H}_t\mathbf{s}+\mathbf{w}_t,
	\end{equation}
	where $\mathbf{w}_t\sim\mathcal{CN}(\mathbf{0},\sigma_w^2\mathbf{I}_N)$.
	
	For OFDM, the modulation transform is the DFT matrix, i.e., $\mathbf{T}_{\mathrm O}=\mathbf{F}$, corresponding to  \(c_1=c_2=0\). Let \(w\in\{\mathrm A,\mathrm O\}\) denote the waveform type, with $\mathbf{T}_w$ representing its corresponding modulation transform. After demodulation, the received signal is
	\begin{align} \label{eq:waveform_channel}
		\mathbf y=\mathbf T_{\mathrm w}\mathbf r
		=\mathbf H_{w}\mathbf x+\mathbf w_{w}.
	\end{align}
	where
	\begin{equation} \label{channel}
		\mathbf{H}_w=\mathbf{T}_w\mathbf{H}_t\mathbf{T}_w^{\mathrm H}.
	\end{equation}
	Thus, \(\mathbf H_{\mathrm A}=\mathbf T_{\mathrm A}\mathbf H_t\mathbf T_{\mathrm A}^{H}\) and \(\mathbf H_{\mathrm O}=\mathbf T_{\mathrm O}\mathbf H_t\mathbf T_{\mathrm O}^{H}\) are the effective channels observed by the AFDM and OFDM detectors, respectively. Since the transforms are unitary, the demodulated noise retains the covariance $\sigma_w^2\mathbf{I}_N$.
	
	The effective AFDM channel also illustrates how delay and Doppler affect the signal-domain structure. For an integer sample delay \(\ell_p=\tau_p/T_s\) and normalized Doppler \(\nu_p=f_p/\Delta f\), the contribution of path \(p\) to \([\mathbf H_{\mathrm A}]_{m,q}\) is
	\begin{align}
		& h_p e^{j2\pi[c_1\ell_p^2-q\ell_p/N+c_2(q^2-m^2)]}
		\notag\\[-1pt]
		&\quad{}\times\frac1N\sum_{n=0}^{N-1}
		e^{-j(2\pi/N)(m-q+\nu_p+2Nc_1\ell_p)n}.
		\label{eq:af_integer_delay}
	\end{align}
	For integer \(\nu_p\) and integer \(2Nc_1\), the path contribution appears at \(q=\langle m+\nu_p+2Nc_1\ell_p\rangle_N\). In this case, choosing
	$2Nc_1=2\left\lceil\max_p|\nu_p|\right\rceil+1$
	separates the index ranges associated with distinct
	paths~\cite{Bemani2023TWC}.

\subsection{NR Short-Block Coding with BG2}
\label{sec:nr_chain}

Both waveforms use the NR downlink shared-channel
(DL-SCH) coding and rate-matching procedures with redundancy
version zero (RV0) and single-layer transmission.
For a given modulation and coding scheme (MCS) table,
the MCS index determines the modulation order $Q_m$ and target
code rate $R_{\mathrm t}$.
The payload length $A$ is obtained from the NR
transport-block-size (TBS) procedure for the specified resource
allocation~\cite{NR38214}.
Each transport block is rate matched to $E=NQ_m$ coded bits
and mapped to $N$ complex modulation symbols, forming
one AFDM or OFDM block.

For the short-payload configurations considered, a $16$-bit
transport-block CRC is appended to each payload.
The resulting $B=A+L_{\mathrm{crc}}$ bits are encoded as a
single LDPC code block using BG2.
Since $B\le192$ for all configurations considered, the lifting
size $Z_c$ is selected as the smallest NR-supported value satisfying
$6Z_c\ge B$.
The resulting systematic LDPC input $\mathbf s_{\mathrm{LDPC}}$ has
length $K=10Z_c$ and consists of the $B$ payload and CRC bits
followed by $K-B$ filler bits.
The filler bits are set to zeros during LDPC encoding
and marked as NULL so that they are excluded from
rate matching~\cite{NR38212}.

The lifted parity-check matrix $\mathbf H_{\mathrm{LDPC}}$
has dimensions $42Z_c\times52Z_c$.
Before puncturing, the full systematic codeword is
\begin{equation}
	\mathbf c=
	\begin{bmatrix}
		\mathbf s_{\mathrm{LDPC}}\\
		\mathbf p
	\end{bmatrix},
	\quad
	\mathbf H_{\mathrm{LDPC}}\mathbf c=\bm 0
	\quad\text{over }\mathbb F_2,
	\label{eq:nr_full_codeword}
\end{equation}
where $\mathbf p$ contains $42Z_c$ parity bits.
The first $2Z_c$ systematic positions are punctured, leaving
$50Z_c$ positions for rate matching.
Using the full circular buffer, RV0 selection starts at
buffer index zero, skips filler positions, and produces
$E=NQ_m$ coded bits.
No position is selected more than once in the configurations
considered.

Let
$\tilde{\mathbf c}
=[\tilde c_0,\ldots,\tilde c_{E-1}]^{T}$
denote the selected coded-bit sequence.
The NR modulation-dependent bit interleaver produces
\begin{equation}
	b_{Q_m k+i}=\tilde c_{iN+k},
	\quad
	0\le i<Q_m,\quad 0\le k<N.
	\label{eq:nr_interleaver}
\end{equation}
Each group of $Q_m$ consecutive interleaved bits is then mapped
to a QAM symbol according to the NR labeling and unit-average-energy
normalization~\cite{NR38211}.
The resulting effective payload rate is $R_{\mathrm{eff}}=A/E$.

The same coded-bit sequence and QAM mapping are used for AFDM and OFDM. Their difference therefore lies in the modulation transform and the resulting effective channel $\mathbf{H}_w$ in (\ref{channel}), providing a common basis for evaluating the two waveforms with the receiver architectures.

\section{Receiver Architectures: Cascaded LMMSE and IDD}
\label{sec:receiver}

We consider two receiver architectures based on the effective channel
$\mathbf H_{ w}$.
The cascaded receiver performs one-pass LMMSE soft detection followed
by LDPC decoding, whereas the IDD receiver exchanges soft information between the detector
and decoder over outer rounds~\cite{Tuchler2002Turbo}.
Conventional NMS decoding is used as the baseline decoder in both architectures. The proposed decoder is introduced in Section~\ref{sec:opt}. Let \(t\) index the outer rounds, with \(t=1\) denoting the initial detection and decoding pass shared by both architectures.


\subsection{Cascaded LMMSE Detection}
\label{sec:lmmse}

Given the received signal $\mathbf y$ in \eqref{eq:waveform_channel}, the LMMSE
detector forms $\hat{\mathbf x}=\mathbf W\mathbf y$ by
minimizing $\mathbb E[\|\mathbf x-\mathbf W\mathbf y\|_2^2]$
over linear filters.
Under zero-mean, unit-covariance symbol priors and
$\mathbf w_{ w}\sim\mathcal{CN}(\mathbf 0,\sigma_w^2\mathbf I_N)$,
the resulting filter is
\begin{equation}
	\mathbf W=
	\bigl(\mathbf H_{ w}^H\mathbf H_{ w}
	+\sigma_w^2\mathbf I_N\bigr)^{-1}\mathbf H_{ w}^H.
	\label{eq:lmmse_filter}
\end{equation}
For each coordinate with
$g_k=[\mathbf W\mathbf H_{ w}]_{kk}>0$,
the gain-normalized observation and its complex residual
interference-plus-noise variance are
\begin{equation}
	z_k=\frac{(\mathbf W\mathbf y)_k}{g_k},
	\qquad
	\sigma_k^2=\frac{1}{g_k}-1,
	\quad k=0,\ldots,N-1.
	\label{eq:lmmse_scalar}
\end{equation}

For demapping, index the real components of the first-round
observations as
\begin{equation}
	\begin{aligned}
		z_{\mathbb R,k}^{(1)}
		&=\operatorname{Re}(z_k),\\
		z_{\mathbb R,N+k}^{(1)}
		&=\operatorname{Im}(z_k),
	\end{aligned}
	\quad k=0,\ldots,N-1.
\end{equation}
For $i=0,\ldots,2N-1$, define
$k(i)=\operatorname{mod}(i,N)$ as the corresponding
complex-symbol index.
For square $2^{Q_m}$ QAM, each real component belongs to a pulse-amplitude modulation (PAM) alphabet $\mathcal{P}$ of size $2^{Q_m/2}$.
Under the Gaussian scalar-channel approximation,
$z_{\mathbb R,i}^{(1)}$ is modeled as the transmitted PAM
component plus zero-mean Gaussian noise with variance
$\sigma_{k(i)}^2/2$.

For $a\in\mathcal P$, let $\beta_j(a)$ denote label bit $j$,
where $j=0,\ldots,Q_m/2-1$.
Let $L_{ij}^{\mathrm a,(1)}$ denote its a priori LLR for
component $i$.
Under the independent-bit prior approximation, the log metric
is
\begin{equation}
	\psi_i^{(1)}(a)
	=-\frac{
		\bigl(z_{\mathbb R,i}^{(1)}-a\bigr)^2
	}{\sigma_{k(i)}^2}
	+\frac12\sum_{j=0}^{Q_m/2-1}
	\bigl(1-2\beta_j(a)\bigr)L_{ij}^{\mathrm a,(1)}.
	\label{eq:pam_metric}
\end{equation}

For $b\in\{0,1\}$, define
$\mathcal P_{j,b}=\{a\in\mathcal P:\beta_j(a)=b\}$.
Marginalizing the candidate weights over these subsets and
subtracting the bit prior gives the extrinsic LLR
\begin{equation}
	\lambda_{ij}^{(1)}
	=\log
	\frac{
		\sum_{a\in\mathcal P_{j,0}}
		\exp\bigl(\psi_i^{(1)}(a)\bigr)
	}{
		\sum_{a\in\mathcal P_{j,1}}
		\exp\bigl(\psi_i^{(1)}(a)\bigr)
	}
	-L_{ij}^{\mathrm a,(1)}.
	\label{eq:pam_ext_llr}
\end{equation}
The first detection pass uses uniform bit priors,
$L_{ij}^{\mathrm a,(1)}=0$, so the extrinsic LLRs coincide
with the demapper's a posteriori probability (APP) LLRs.
Let $q=0,\ldots,E-1$ index the transmitted coded bits $b_q$.
The component-wise LLRs $\lambda_{ij}^{(1)}$ are rearranged
into transmitted-bit order according to the NR QAM labeling
to obtain $\lambda_q^{(1)}$.

To interface the detector with the LDPC decoder, let
$\pi(q)$ denote the variable-node index in the full LDPC
codeword corresponding to $b_q$. This mapping accounts
for fixed puncturing, RV0 bit selection, and bit interleaving.
Let $\mathcal F$ denote the known-zero filler positions.
In the absence of repeated bit selection, the decoder
input at outer round $t$ is
\begin{equation}
	\ell_v^{(t)}=
	\begin{cases}
		\lambda_q^{(t)}, & v=\pi(q),\\
		+\infty, & v\in\mathcal F,\\
		0, & \text{otherwise}.
	\end{cases}
	\label{eq:nr_rate_recovery}
\end{equation}
Thus, known-zero filler positions receive infinite positive
LLRs, while punctured and unselected nonfiller positions
receive zero LLRs. The cascaded receiver uses this rule only at \(t=1\), whereas IDD reuses it in every subsequent outer round.

The decoder processes $\ell_v^{(1)}$ and returns the APP
LLRs $L_v^{\mathrm{APP},(1)}$. The receiver then forms
hard decisions on the payload and CRC positions and
performs the CRC check. The one-pass receiver invokes
the detector and decoder only once. 

\subsection{Conventional Flooding NMS Decoding}
\label{sec:flooding}

Based on the $\ell_v^{(t)}$ from the detector, the conventional decoder applies NMS
decoding to the BG2 Tanner graph~\cite{ChenFossorier2002}.
Let $\mathcal N(a)$ denote the variable-node neighbors of
check node $a$, and let $\mathcal M(v)$ denote the check-node
neighbors of variable node $v$.
Within outer round $t$, let $q_{va}^{(t,s)}$ and
$r_{av}^{(t,s)}$ denote the variable-to-check and
check-to-variable messages after $s$ flooding sweeps.
Let $S_t$ denote the prescribed number of sweeps in that
decoder invocation.

At sweep $s+1$, all check nodes update their outgoing
messages using the variable-to-check messages from the preceding sweep as
\begin{equation}
	r_{av}^{(t,s+1)}
	=\alpha
	\prod_{u\in\mathcal N(a)\setminus\{v\}}
	\operatorname{sgn}\bigl(q_{ua}^{(t,s)}\bigr)
	\min_{u\in\mathcal N(a)\setminus\{v\}}
	\bigl|q_{ua}^{(t,s)}\bigr|,
	\label{eq:flood_check}
\end{equation}
where $0<\alpha\le1$ is the normalization factor.
After all check-node updates are completed, each variable
node updates its APP LLR and outgoing messages as
\begin{align}
	L_v^{(t,s+1)}
	&=\ell_v^{(t)}
	+\sum_{a\in\mathcal M(v)}r_{av}^{(t,s+1)},
	\label{eq:flood_app}\\
	q_{va}^{(t,s+1)}
	&=L_v^{(t,s+1)}-r_{av}^{(t,s+1)},
	\label{eq:flood_var}
\end{align}
for $s=0,\ldots,S_{t}-1$.
The check-node update excludes the destination variable,
while the variable-to-check update removes the contribution of the destination
check.
The detector input $\ell_v^{(t)}$ is used throughout the
sweeps of the current outer round.
For the first decoder invocation, the variable-to-check
messages are initialized as $q_{va}^{(1,0)}=\ell_v^{(1)}$.
In subsequent IDD rounds, the 
messages are retained from the preceding invocation, i.e, $q_{va}^{(t,0)}
=q_{va}^{(t-1,S_{t-1})},
 t\ge2$.
After $S_t$ sweeps, the decoder output is
\begin{equation}
	L_v^{\mathrm{APP},(t)}=L_v^{(t,S_t)}.
	\label{eq:flood_output}
\end{equation}
Hard decisions are obtained by assigning one to negative APP LLRs and zero
otherwise.
The payload and CRC decisions determine whether the decoding attempt is successful.


\subsection{Soft Parallel Interference Cancellation for IDD}
\label{sec:idd}

When the initial decoding attempt fails the CRC check and another outer round is
available, the IDD receiver uses the decoder APP LLRs to
update the detector's bit priors.
These priors provide soft means for parallel interference
cancellation and variances for characterizing the residual uncertainty.

We use the real-valued representation
\begin{equation}
	\mathbf x_{\mathbb R}=
	\begin{bmatrix}
		\operatorname{Re}(\mathbf x)\\
		\operatorname{Im}(\mathbf x)
	\end{bmatrix},
	\qquad
	\mathbf y_{\mathbb R}
	=\mathbf H_{\mathbb R}\mathbf x_{\mathbb R}
	+\mathbf w_{\mathbb R},
\end{equation}
where $\mathbf y_{\mathbb R}$ and $\mathbf w_{\mathbb R}$
use the same stacking order, and
\begin{equation}
	\mathbf H_{\mathbb R}=
	\begin{bmatrix}
		\operatorname{Re}(\mathbf H_{w})&
		-\operatorname{Im}(\mathbf H_{w})\\
		\operatorname{Im}(\mathbf H_{w})&
		\operatorname{Re}(\mathbf H_{w})
	\end{bmatrix}.
	\label{eq:real_receiver_matrix}
\end{equation}
The real noise covariance is
$(\sigma_w^2/2)\mathbf I_{2N}$.
All outer rounds reuse the same observation
$\mathbf y_{\mathbb R}$ and channel matrix
$\mathbf H_{\mathbb R}$.

\subsubsection{Moment update from decoder feedback}

Let $L_v^{\mathrm{APP},(t)}$ denote the decoder APP LLR at
variable node $v$ after outer round $t$.
The transmitted-bit priors are initialized as
$L_q^{\mathrm a,(1)}=0$.
For an additional round $t\ge2$, they are updated as
\begin{equation}
	L_q^{\mathrm a,(t)}
	=(1-\eta)L_q^{\mathrm a,(t-1)}
	+\eta\,\operatorname{sat}_b
	\bigl(L_{\pi(q)}^{\mathrm{APP},(t-1)}\bigr),
	\quad 0\le q<E,
	\label{eq:idd_app_feedback}
\end{equation}
where $0<\eta\le1$ is the damping factor and
$\operatorname{sat}_b(\cdot)$ clips its argument to $[-b,b]$
for $b>0$.

The QAM bit mapping rearranges these transmitted-bit priors
into component-wise priors $L_{ij}^{\mathrm a,(t)}$,
where $i=0,\ldots,2N-1$ and $j=0,\ldots,Q_m/2-1$.
Under the factorized bit-prior approximation, we have
\begin{align}
	\zeta_i^{(t)}(a)
	&=\frac12\sum_{j=0}^{Q_m/2-1}
	\bigl(1-2\beta_j(a)\bigr)L_{ij}^{\mathrm a,(t)},\\
	P_i^{(t)}(a)
	&=\frac{\exp\bigl(\zeta_i^{(t)}(a)\bigr)}
	{\sum_{u\in\mathcal P}
		\exp\bigl(\zeta_i^{(t)}(u)\bigr)}.
\end{align}
The corresponding prior mean and variance are
\begin{align}
	\mu_i^{(t)}
	&=\sum_{a\in\mathcal P}aP_i^{(t)}(a),\\
	v_i^{(t)}
	&=\sum_{a\in\mathcal P}
	\bigl(a-\mu_i^{(t)}\bigr)^2P_i^{(t)}(a).
	\label{eq:receiver_moments}
\end{align}
The mean estimates the transmitted component, and the
variance quantifies the uncertainty around that estimate.

\subsubsection{Parallel cancellation and unit-gain filtering}

Let $\mathbf h_i$ denote column $i$ of $\mathbf H_{\mathbb R}$,
and collect the component-wise moments in
$\bm\mu^{(t)}$ and $\mathbf v^{(t)}$.
Approximating the component estimation errors as uncorrelated,
we form the common centered residual and covariance
\begin{align}
	\mathbf r^{(t)}
	&=\mathbf y_{\mathbb R}
	-\mathbf H_{\mathbb R}\bm\mu^{(t)},\\
	\mathbf C^{(t)}
	&=\mathbf H_{\mathbb R}
	\operatorname{diag}\bigl(\mathbf v^{(t)}\bigr)
	\mathbf H_{\mathbb R}^T
	+\frac{\sigma_w^2}{2}\mathbf I_{2N}.
	\label{eq:idd_covariance}
\end{align}

To detect component $i$, we restore its mean contribution:
\begin{align}
	\mathbf r_i^{(t)}
	&=\mathbf r^{(t)}+\mathbf h_i\mu_i^{(t)} \notag\\
	&=\mathbf h_i x_{\mathbb R,i}
	+\sum_{\substack{m=0\\m\ne i}}^{2N-1}
	\mathbf h_m
	\bigl(x_{\mathbb R,m}-\mu_m^{(t)}\bigr)
	+\mathbf w_{\mathbb R}.
\end{align}
Thus, the desired component is retained, while the estimated
contributions of the other components are canceled.
The residual interference-plus-noise covariance is
\begin{align}
	\mathbf C_i^{(t)}
	&=\sum_{\substack{m=0\\m\ne i}}^{2N-1}
	v_m^{(t)}\mathbf h_m\mathbf h_m^T
	+\frac{\sigma_w^2}{2}\mathbf I_{2N} \notag\\
	&=\mathbf C^{(t)}
	-v_i^{(t)}\mathbf h_i\mathbf h_i^T.
\end{align}

For each nonzero $\mathbf h_i$, we apply the unit-gain
minimum-variance filter
\begin{equation}
	\mathbf p_i^{(t)}
	=\underset{\mathbf p:\,\mathbf p^T\mathbf h_i=1}
	{\operatorname{arg\,min}}\;
	\mathbf p^T\mathbf C_i^{(t)}\mathbf p.
	\label{eq:idd_unit_gain}
\end{equation}
Under the unit-gain constraint, $\mathbf p^T\mathbf C_i^{(t)}\mathbf p
=\mathbf p^T\mathbf C^{(t)}\mathbf p-v_i^{(t)}$, so
the two objectives therefore have the same minimizer.
For $\sigma_w^2>0$, the solution can be computed from the
common covariance as
\begin{align}
	\rho_i^{(t)}
	&=\mathbf h_i^T
	\bigl(\mathbf C^{(t)}\bigr)^{-1}\mathbf h_i,\\
	\mathbf p_i^{(t)}
	&=\frac{
		\bigl(\mathbf C^{(t)}\bigr)^{-1}\mathbf h_i
	}{\rho_i^{(t)}}.
\end{align}

The resulting scalar observation and residual variance are
\begin{align}
	z_{\mathbb R,i}^{(t)}
	&=\bigl(\mathbf p_i^{(t)}\bigr)^T\mathbf r_i^{(t)}
	\notag\\
	&=\mu_i^{(t)}
	+\frac{
		\mathbf h_i^T
		\bigl(\mathbf C^{(t)}\bigr)^{-1}\mathbf r^{(t)}
	}{\rho_i^{(t)}},\\
	s_i^{2,(t)}
	&=\bigl(\mathbf p_i^{(t)}\bigr)^T
	\mathbf C_i^{(t)}\mathbf p_i^{(t)}
	=\frac{1}{\rho_i^{(t)}}-v_i^{(t)}.
	\label{eq:idd_scalar_channel}
\end{align}
The subtraction of $v_i^{(t)}$ excludes the desired component's
uncertainty from its own interference-plus-noise variance.

\subsubsection{Demapping, rate recovery, and termination}

Approximating the filtered residual interference as Gaussian
with real-component variance $s_i^{2,(t)}$, we obtain
the log metric as
\begin{equation}
	\psi_i^{(t)}(a)
	=-\frac{
		\bigl(z_{\mathbb R,i}^{(t)}-a\bigr)^2
	}{2s_i^{2,(t)}}
	+\zeta_i^{(t)}(a).
\end{equation}
Following \eqref{eq:pam_ext_llr}, the extrinsic LLR for
label bit $j$ of component $i$ is
\begin{equation}
	\lambda_{ij}^{(t)}
	=\log
	\frac{
		\sum_{a\in\mathcal P_{j,0}}
		\exp\bigl(\psi_i^{(t)}(a)\bigr)
	}{
		\sum_{a\in\mathcal P_{j,1}}
		\exp\bigl(\psi_i^{(t)}(a)\bigr)
	}
	-L_{ij}^{\mathrm a,(t)}.
\end{equation}
These component-wise LLRs are reordered into transmitted-bit
order to obtain $\lambda_q^{(t)}$ and mapped to the full LDPC graph using the rate-recovery rule based on (\ref{eq:nr_rate_recovery}).

The decoder then performs another invocation of NMS decoding and checks the CRC. A successful CRC check terminates the receiver; otherwise, the updated APP LLRs are fed back to the detector if another outer round is available.

\section{Proposed Short-Block LDPC Decoder}
\label{sec:opt}

To improve decoding performance of short-block LDPC decoding, we combine
stateful row-layered NMS decoding with CRC-triggered dual-basis list postprocessing. The decoder first performs conventional iterative recovery using the available detector LLRs. If the resulting decision fails the CRC check, a
compact reliability-ordered list is examined. When this list contains no
CRC-compatible candidate, a bounded dual-basis expansion generates
additional candidates using both final and historical soft reliabilities. The expanded candidates are then evaluated using CRC constraints and their consistency with the original channel observation. The proposed scheme is applicable to both cascaded LMMSE and IDD receivers in Section~\ref{sec:receiver}.

\subsection{Stateful Row-Layered NMS  Decoding}
\label{sec:layered}

To improve the decoding performance, we introduce the following decoding method. Let $\ell_v^{(t)}$ denote the rate-recovered detector LLR at
variable node $v$ in outer round $t$, and let
$r_{av}^{(t-1,\mathrm{end})}$ denote the check-to-variable
message retained from the preceding decoder invocation.
At the beginning of round $t$, the decoder restores the
check-message state and initializes its running variable
beliefs:
\begin{align}
	r_{av}^{(t)}
	&\gets r_{av}^{(t-1,\mathrm{end})},
	\label{eq:outer_state}\\
	L_v^{(t)}
	&\gets \ell_v^{(t)}
	+\sum_{a\in\mathcal M(v)}r_{av}^{(t)}.
	\label{eq:layered_rebase}
\end{align}
For the first decoder invocation, all check-to-variable messages are initialized to zero. Known-zero filler variables remain fixed throughout decoding.

During each sweep, the decoder processes the active check rows
sequentially. For a check node $a$ and each neighboring variable node $v\in\mathcal{N}(a)$, the variable-to-check message is obtained by removing the stored contribution of check node $a$
\begin{align} \label{eq:layered_update1}
	q_{va}^{(t)}
	=L_v^{(t)}-r_{av}^{(t)}.
\end{align}
The new check-to-variable message is computed using the normalized min-sum rule:
\begin{align} \label{eq:layered_update2}
	r_{av}^{+,(t)}
	=\alpha
	\prod_{u\in\mathcal N(a)\setminus\{v\}}
	\operatorname{sgn}\bigl(q_{ua}^{(t)}\bigr)
	\min_{u\in\mathcal N(a)\setminus\{v\}}
	\bigl|q_{ua}^{(t)}\bigr|,
\end{align}
where $0<\alpha\leq1$ is the normalization factor. The variable-node belief and stored check message are then updated as
\begin{align} \label{eq:layered_update3}
	L_v^{(t)}
	\gets L_v^{(t)}
	+r_{av}^{+,(t)}-r_{av}^{(t)},
\end{align}
\begin{align} \label{eq:layered_update4}
	r_{av}^{(t)}
	\gets r_{av}^{+,(t)}.
\end{align}
The updated beliefs are immediately available to subsequent check-node updates within the same sweep~\cite{Hocevar2004Layered}.

After $S_t$ sweeps, the decoder outputs
\begin{equation}
	L_v^{\mathrm{APP},(t)}=L_v^{(t)}.
\end{equation}
Hard decisions are obtained by assigning one to negative APP LLRs and zero otherwise. The resulting payload and CRC bits are checked to determine decoding success.

\subsection{CRC-Triggered Dual-Basis List Postprocessing}
\label{sec:crc_list}


When the prescribed iterative decoding process fails the CRC check, the receiver performs list-based postprocessing to search for alternative codeword candidates. The search uses two reliability bases constructed from the final decoder output and the soft information accumulated throughout receiver processing~\cite{FossorierLin1995OSD,Yue2021PBOSD,Zhou2019CRCLDPC}.

\begin{figure*}[tp]
	\centering
	\includegraphics[width=0.95\textwidth]{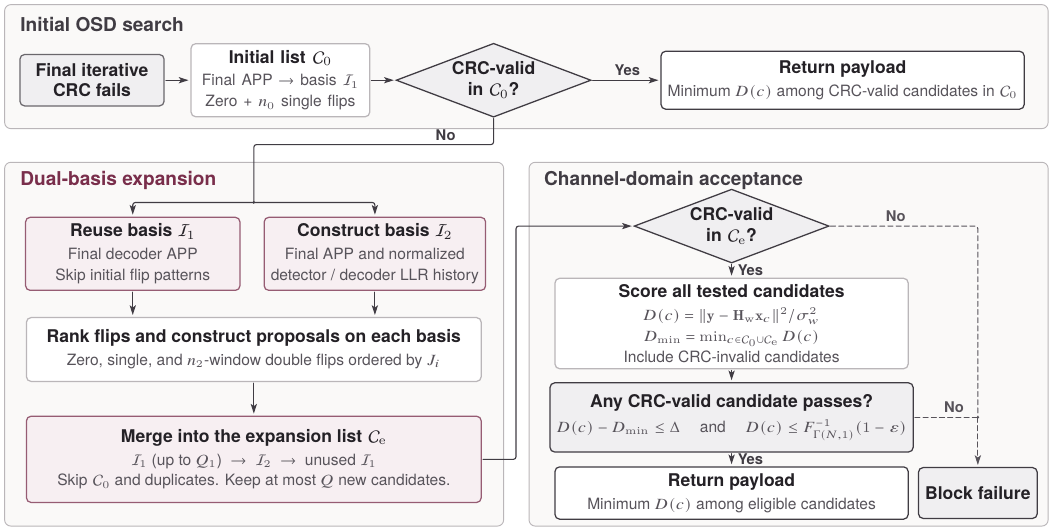}
	\caption{Flowchart of CRC-triggered dual-basis list
		postprocessing.}
	\label{fig:process}
	\end{figure*}

Algorithm~\ref{alg:dual_basis_expansion} summarizes the list
search triggered by CRC failure after the final iterative
decoding round, including the channel-domain acceptance
tests described in Section~\ref{sec:list_cost}.
Fig.~\ref{fig:process} illustrates the corresponding
processing flow, from the initial ordered statistics decoding (OSD) search to conditional
dual-basis expansion and candidate acceptance.

\begin{algorithm}[!t]
	\caption{CRC-Triggered Dual-Basis List Expansion}
	\label{alg:dual_basis_expansion}
	\small
	\begin{algorithmic}[1]
		\Require Initial LMMSE LLRs and decoder APP history
		\Require $\widetilde{\mathbf G}$, $\mathbf y$, $\mathbf H_{\mathrm w}$, $\sigma_w^2$, and receiver parameters
		\Ensure Decoded payload or block failure
		\State Select $\mathcal I_1$ using the final APP in \eqref{eq:dual_basis_reliability}
		\State Form $\mathcal C_0$ via \eqref{eq:basis_solve} from zero and the $n_0$ least reliable single flips
		\State $\mathcal V_0\gets \{c\in\mathcal C_0:\mathbf e_c=\mathbf 0\}$
		\If{$\mathcal V_0\ne\emptyset$}
			\State \Return payload of $\arg\min_{c\in\mathcal V_0}D(c)$
		\EndIf
		\State Form $\boldsymbol\xi_2$ by \eqref{eq:dual_basis_reliability} and select $\mathcal I_2$
		\For{$i\in\{1,2\}$}
			\State Form the zero pattern and all single flips
			\State Add double flips within the $n_2$ least reliable positions
			\If{$i=1$}
				\State Skip patterns already tested in the initial list
			\EndIf
			\State Rank patterns by $J_i(\mathbf f)$ in \eqref{eq:dual_basis_pattern_cost}
			\State Solve \eqref{eq:basis_solve} for up to $Q$ ranked proposals
		\EndFor
		\State Take up to $Q_1$ new candidates from stream 1
		\State Fill up to $Q$ total from stream 2, then unused stream 1
		\Statex \hspace{\algorithmicindent} Skip duplicates and members of $\mathcal C_0$ in forming $\mathcal C_{\mathrm e}$
		\If{no candidate in $\mathcal C_{\mathrm e}$ satisfies the CRC}
			\State \Return block failure
		\EndIf
		\State Score $\mathcal C_0\cup\mathcal C_{\mathrm e}$ by \eqref{eq:list_metric} and find $D_{\min}$
		\State Let $\mathcal V_{\mathrm e}$ be candidates in $\mathcal C_{\mathrm e}$ satisfying \eqref{eq:dual_basis_channel_gate}
		\If{$\mathcal V_{\mathrm e}=\emptyset$}
			\State \Return block failure
		\EndIf
		\State \Return payload of $\arg\min_{c\in\mathcal V_{\mathrm e}}D(c)$
	\end{algorithmic}
\end{algorithm}

\subsubsection{Expanded generator and reliability bases}

Let $\mathbf u\in\mathbb F_2^{A}$ denote the payload, and let
$\mathbf C_{\mathrm{crc}}\in
\mathbb F_2^{L_{\mathrm{crc}}\times A}$
denote the CRC mapping matrix.
With CRC attachment, the transmitted rate-matched bit vector is
$\mathbf b=\mathbf G_0\mathbf u$, where
$\mathbf G_0\in\mathbb F_2^{E\times A}$ incorporates the
standard LDPC encoder and rate matching.

To represent candidates that may violate the CRC constraint, introduce an auxiliary CRC discrepancy
$\mathbf e\in\mathbb F_2^{L_{\mathrm{crc}}}$.
The corresponding transmitted vector is
\begin{equation}
	\mathbf b(\mathbf u,\mathbf e)
	=\widetilde{\mathbf G}
	\begin{bmatrix}
		\mathbf u\\
		\mathbf e
	\end{bmatrix},
	\quad
	\widetilde{\mathbf G}
	=[\mathbf G_0\ \mathbf G_{\mathrm{crc}}],
	\label{eq:augmented_generator}
\end{equation}
where $\widetilde{\mathbf G}\in\mathbb F_2^{E\times B}$ The valid CRC-constrained codewords correspond to $\mathbf{e}=\mathbf{0}$, whereas allowing nonzero $\mathbf{e}$ expands the candidate search space.

Let $T_{end}$ denote the final decoding round, and let
$\boldsymbol\Lambda^{(t)}\in\mathbb R^E$ collect the
transmitted-position decoder APP LLRs, i.e, $\Lambda_q^{(t)}
=L_{\pi(q)}^{\mathrm{APP},(t)},
\quad q=0,\ldots,E-1$.
Let $\boldsymbol\lambda^{(1)}$ collect the transmitted-bit
LLRs from the initial LMMSE detection, before LDPC decoding.
We construct two signed reliability vectors:
\begin{subequations}
	\label{eq:dual_basis_reliability}
	\begin{align}
		\boldsymbol\xi_1
		&=\boldsymbol\Lambda^{(T_{end})},\\
		\boldsymbol\xi_2
		&=\omega\,\mathcal U(\boldsymbol\Lambda^{(T_{end})})
		+(1-\omega)\,\overline{\boldsymbol\Lambda},\\
		\overline{\boldsymbol\Lambda}
		&=\frac{
			\mathcal U(\boldsymbol\lambda^{(1)})
			+\sum_{t=1}^{T_{end}}\mathcal U(\boldsymbol\Lambda^{(t)})
		}{T_{end}+1}.
	\end{align}
\end{subequations}
Here, $0\le\omega\le1$ controls the contribution of the
final APP relative to the normalized history.
The normalization operator is
\begin{equation}
	[\mathcal U(\mathbf z)]_q
	=\operatorname{sat}_{U_{\max}}\!\left(
	\frac{z_q}{
		\max\{
		\operatorname{median}_{0\le m<E}|z_m|,
		\delta
		\}}
	\right),
	\label{eq:dual_basis_normalization}
\end{equation}
where $U_{\max}>0$ is the clipping level and $\delta>0$
is a positive normalization floor.
The median scale reduces sensitivity to the overall LLR scale, while clipping limits the influence of
large individual values.
The first reliability vector represents the final decoder APP information, whereas the second combines the final APP with the normalized reliability history. For one-pass reception, the history consists of the initial detector output and the APP output of the single decoding invocation. For IDD, it additionally incorporates the APP information from the preceding outer rounds.

For each $i\in\{1,2\}$, the rows of
$\widetilde{\mathbf G}$ are sorted in decreasing order of
$|\xi_{i,q}|$. A row is selected whenever it increases
the binary rank until $B$ linearly independent rows have been obtained.
Assuming $\widetilde{\mathbf G}$ has full column rank,
this procedure produces  a square invertible submatrix $\widetilde{\mathbf{G}}_{\mathcal{I}_i}\in\mathbb{F}_2^{B\times B}$, where $\mathcal I_i(p)$ denotes the transmitted position associated with $p$, where $p=0,\ldots,B-1$.
The corresponding hard-decision vector
$\widehat{\mathbf b}_i\in\mathbb F_2^B$ has entry one
when $\xi_{i,\mathcal I_i(p)}<0$ and zero otherwise.

For a basis flip pattern $\mathbf f\in\mathbb F_2^B$,
the associated candidate is obtained by solving
\begin{equation}
	\widetilde{\mathbf G}_{\mathcal I_i}
	\begin{bmatrix}
		\mathbf u\\
		\mathbf e
	\end{bmatrix}
	=\widehat{\mathbf b}_i+\mathbf f.
	\label{eq:basis_solve}
\end{equation}
The binary inverse is computed once for all patterns and reused for all candidate patterns.
Since the two reliability vectors can produce different bases and hard decisions, they provide complementary candidate lists.

\subsubsection{Bounded candidate enumeration}

Let $n_0$ denote the size of the initial single-flip window
and $n_2$ the size of the expanded double-flip window,
with $0\le n_0,n_2\le B$.
The initial list $\mathcal{C}_0$ is constructed using the first basis. It contains the zero
pattern and all single-bit flips among the $n_0$
least reliable basis positions.
Its size is therefore $M_0=1+n_0$.
If the list contains any CRC-compatible candidates,
the receiver outputs the payload associated with the candidate having the smallest channel observation distance defined in \eqref{eq:list_metric}.

If the initial list contains no CRC-compatible candidate,
the receiver generates additional candidates from both bases.
For each basis, the expanded patterns include zero pattern, all single-bit
flips, and double-bit flips restricted to the $n_2$
least reliable basis positions.
Patterns already examined in the initial list are excluded from the first-basis expansion.

Within each basis, candidate patterns are ranked according to
\begin{equation}
	J_i(\mathbf f)
	=\sum_{p=0}^{B-1}
	f_p\,|\xi_{i,\mathcal I_i(p)}|.
	\label{eq:dual_basis_pattern_cost}
\end{equation}
For independent bits with exact LLRs, this metric represents the increase in
negative log-probability relative to the basis
hard decision.
Here, it serves as a ranking rule for the bounded search.

Let $Q$ denote the maximum number of additional distinct
candidates to be tested, and let $Q_1$ denote the initial
allocation to the first basis, with $0\le Q_1\le Q$.
Each basis supplies at most $Q$ proposals in ascending order of $J_i(\mathbf{f})$.
The receiver first selects up to $Q_1$ new candidates
from the first basis, fills the remaining budget with
previously unseen candidates from the second basis,
and then uses unused candidates from the first basis if necessary.
Duplicates are identified using the $(\mathbf u,\mathbf e)$
coordinates, including candidates already contained in $\mathcal{C}_0$.
Consequently, the resulting expansion contains at most $Q$ additional
distinct candidates.

The CRC constraint can also be expressed directly in
the basis coordinates.
Define
\begin{equation}
	\mathbf J_e=
	[\,\mathbf 0_{L_{\mathrm{crc}}\times A}\
	\mathbf I_{L_{\mathrm{crc}}}\,].
\end{equation}
~\eqref{eq:basis_solve} implies that a pattern
is CRC-compatible if and only if
\begin{equation}
	\mathbf D_i\mathbf f
	=\mathbf D_i\widehat{\mathbf b}_i,
	\quad
	\mathbf D_i
	=\mathbf J_e
	\bigl(\widetilde{\mathbf G}_{\mathcal I_i}\bigr)^{-1}.
	\label{eq:list_crc_syndrome}
\end{equation}
This condition is equivalent to requiring
$\mathbf e=\mathbf 0$ in the reconstructed candidate.

\subsection{Channel-Domain Candidate Acceptance}
\label{sec:list_cost}

The CRC constraint identifies candidates that belong to the valid transmitted code, but multiple CRC-compatible candidates may still exist. We therefore evaluate the consistency of the candidates with the original channel observation. For a candidate $c=(\mathbf u_c,\mathbf e_c)$, let
$\mathbf x_c$ denote the corresponding QAM vector obtained from
$\mathbf b(\mathbf u_c,\mathbf e_c)$.
Using the original detector observation in
\eqref{eq:waveform_channel}, define the normalized channel-domain distance
\begin{equation}
	D(c)
	=\frac{
		\|\mathbf y-\mathbf H_{\mathrm w}\mathbf x_c\|_2^2
	}{\sigma_w^2},
	\label{eq:list_metric}
\end{equation}
which accounts for the channel coupling across
waveform coordinates.

Let $\mathcal C_0$ contain the candidates tested in the
initial list, and let $\mathcal C_{\mathrm e}$ contain
the additional distinct candidates tested during expansion.
If $\mathcal C_{\mathrm e}$ contains no CRC-compatible
candidate, the receiver declares a block failure without
evaluating the expansion metrics.
Otherwise, it scores every tested candidate in
\begin{equation}
	\mathcal C_{\mathrm{raw}}
	=\mathcal C_0\cup\mathcal C_{\mathrm e},
	\qquad
	D_{\min}
	=\min_{c\in\mathcal C_{\mathrm{raw}}}D(c).
\end{equation}
Candidates with $\mathbf e_c\ne\mathbf 0$ are valid
rate-matched LDPC outputs in the expanded search space
and are included when computing $D_{\min}$.

An expanded candidate $c\in\mathcal C_{\mathrm e}$ is
eligible for output if
\begin{equation}
	\begin{aligned}
		\mathbf e_c&=\mathbf 0,\\
		D(c)-D_{\min}&\le\Delta,\\
		D(c)&\le F^{-1}_{\Gamma(N,1)}(1-\varepsilon),
	\end{aligned}
	\label{eq:dual_basis_channel_gate}
\end{equation}
where $\Delta\ge0$ is the relative distance threshold
and $0<\varepsilon<1$ determines the absolute threshold.
The relative condition requires the candidate likelihood
to be at least $\exp(-\Delta)$ times that of the best
tested candidate.

The receiver outputs the eligible candidate with the
smallest $D(c)$ and declares a block failure if the
eligible set is empty.
These channel-domain gates apply only to the expansion
stage.
An iterative decision that passes CRC is accepted directly,
while a successful initial list search selects the
minimum-distance CRC-compatible candidate without the
additional gates.

	\section{Simulation Results}
	\label{sec:sim}

	\subsection{Simulation Setup}
	We consider a single-layer link with $N=64$ data-bearing modulation
	coordinates, $15$~kHz subcarrier spacing, and a carrier frequency of
	$5.8$~GHz. The length is 16 samples. For
	AFDM, the chirp parameters are set as $c_1=3/(2N)$ and $c_2=0$, while OFDM uses
	$c_1=c_2=0$. Both waveforms carry one complete rate-matched BG2 block in
	each modulation block. Table~\ref{tab:sim_mcs}
	lists the three MCS configurations .
	\begin{table}[!t]
		\caption{NR BG2 configurations used in the simulations.}
		\label{tab:sim_mcs}
		\centering
		\begin{tabular}{c c r r r r r}
			\hline
			MCS & Modulation & $1024R_{\mathrm{t}}$ & $A$ & $E$ & $Z_c$ & $R_{\mathrm{eff}}$ \\
			\hline
			5  & QPSK   & 379 & 40  & 128 & 10 & 0.3125  \\
			9  & QPSK   & 679 & 80  & 128 & 16 & 0.6250  \\
			13 & 16-QAM & 490 & 120 & 256 & 24 & 0.46875 \\
			\hline
		\end{tabular}
	\end{table}
	The path delays and powers follow the $3$-rd generation partnership project (3GPP) tapped delay line
	(TDL) models TDL-A through TDL-E in~\cite{TR38901},
	with root-mean-square (RMS) delay spreads of $30$, $100$,
	and $300$~ns and terminal speeds of $0$, $250$, and
	$500$~km/h.
	The Doppler shifts of individual paths follow the classical Jakes
	distribution.
	
	Four configurations are considered: flooding LMMSE,
	flooding IDD, proposed LMMSE, and proposed IDD. The flooding configurations use conventional flooding NMS decoding, whereas the proposed configurations employ stateful row-layered NMS with conditional dual-basis list postprocessing. For LMMSE reception, the detector is executed once with uniform symbol priors, followed by 20 decoder sweeps.
	For IDD, the receiver performs up to four outer detection--decoding rounds, with 12 min-sum sweeps per round and CRC-based early termination. The proposed postprocessor uses the same candidate expansion and channel-domain acceptance settings in both receiver architectures.

	\subsection{BLER Performance of the Proposed Decoder}	
	\begin{figure*}[!t]
		\centering
		\includegraphics[width=0.96\textwidth]{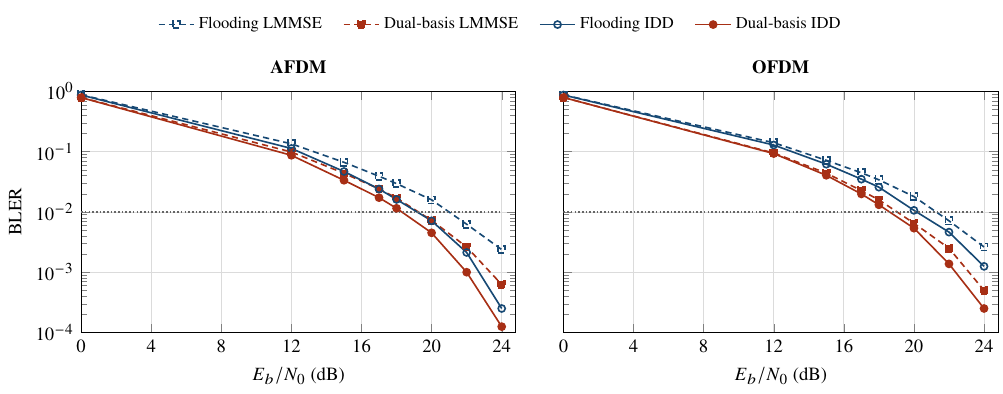}
		\caption{BLER under TDL-C for MCS~9 at
			250~km/h and 100~ns RMS delay spread. The dotted horizontal line indicates
			the $10^{-2}$ BLER target.}
		\label{fig:sim_bler}
	\end{figure*}
	
	Fig.~\ref{fig:sim_bler} compares the receivers for MCS~9 under
	TDL-C at 250~km/h and 100~ns RMS delay spread. The proposed decoding scheme improves block error rate
	(BLER) performance for both waveforms under both LMMSE
	and IDD detection. The improvement is particularly evident around the $10^{-2}$ BLER target, showing that the additional candidate search can recover blocks that remain undecodable with conventional flooding NMS. IDD provides further gains by feeding decoder information back to the detector. This improvement is observed for both waveforms, although its incremental benefit becomes smaller with the proposed decoder. The interaction between waveform and decoder design is also evident in the threshold comparison. Under cascaded LMMSE detection, the slight AFDM advantage observed with flooding NMS is reversed, with OFDM reaching the target at approximately 0.21 dB lower $E_b/N_0$. Under IDD, AFDM retains a lower threshold, but its advantage decreases from approximately 0.98 dB to 0.31 dB with the proposed decoder.

\begin{figure*}[!t]
	\centering
	\includegraphics[width=0.96\textwidth]{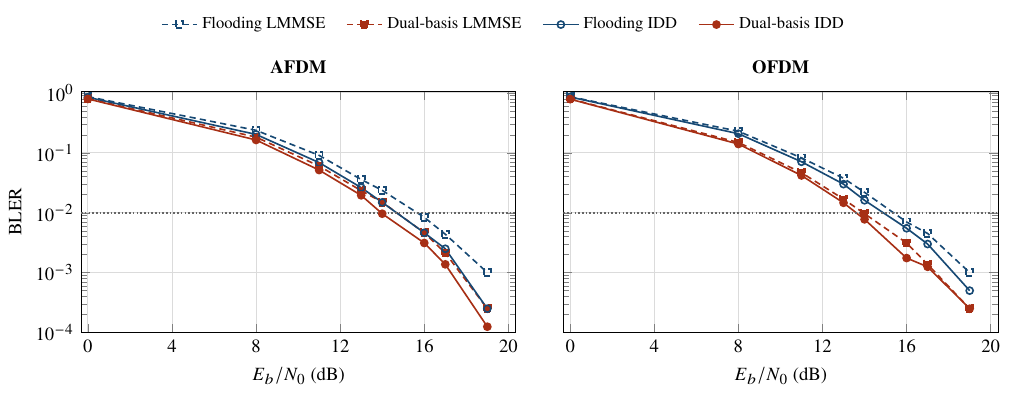}
	\caption{BLER for MCS~5 under TDL-A at 500~km/h and
		300~ns RMS delay spread. The dotted horizontal line
		marks the $10^{-2}$ BLER target.}
	\label{fig:bler_mcs5_tdla_500_300}
\end{figure*}

\begin{figure*}[!t]
	\centering
	\includegraphics[width=0.96\textwidth]{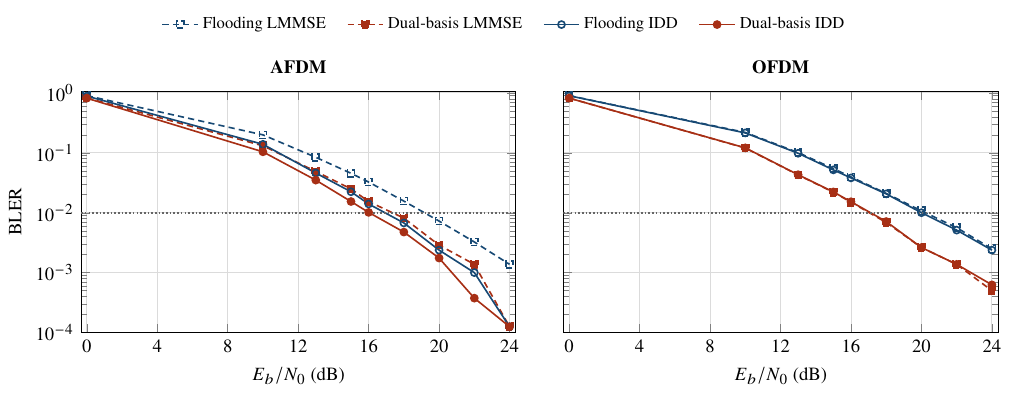}
	\caption{BLER for MCS~9 under TDL-B at 0~km/h and
		300~ns RMS delay spread. The dotted horizontal line
		marks the $10^{-2}$ BLER target.}
	\label{fig:bler_mcs9_tdlb_0_300}
\end{figure*}

\begin{figure*}[!t]
	\centering
	\includegraphics[width=0.96\textwidth]{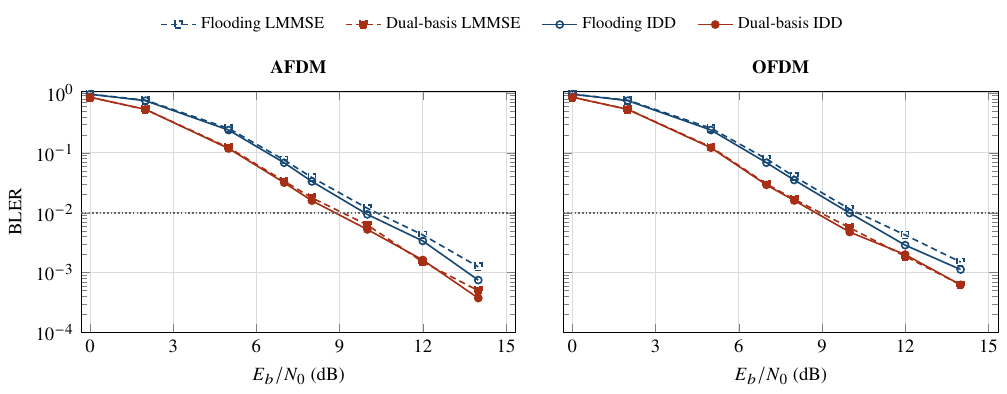}
	\caption{BLER for MCS~9 under TDL-D at 500~km/h and
		30~ns RMS delay spread. The dotted horizontal line
		marks the $10^{-2}$ BLER target.}
	\label{fig:bler_mcs9_tdld_500_30}
\end{figure*}

\begin{figure*}[!t]
	\centering
	\includegraphics[width=0.96\textwidth]{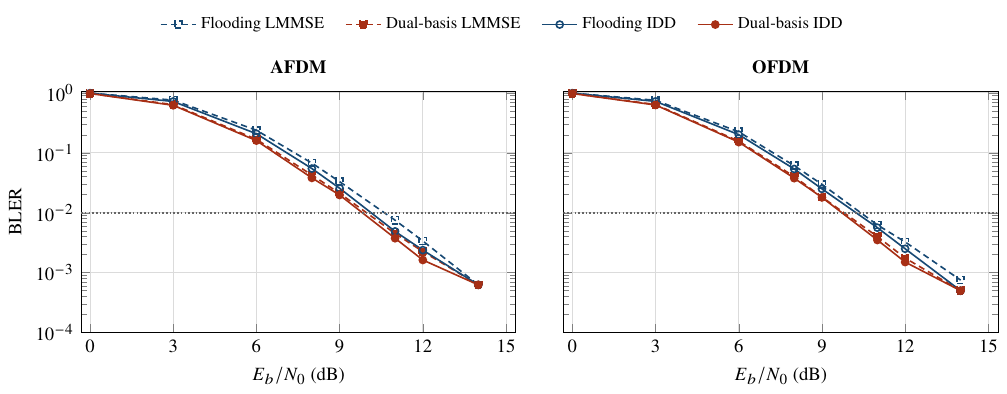}
	\caption{BLER for MCS~13 under TDL-E at 250~km/h and
		100~ns RMS delay spread. The dotted horizontal line
		marks the $10^{-2}$ BLER target.}
	\label{fig:bler_mcs13_tdle_250_100}
\end{figure*}

Figures~\ref{fig:bler_mcs5_tdla_500_300}--\ref{fig:bler_mcs13_tdle_250_100}
extend the TDL-C example in Fig.~\ref{fig:sim_bler} to four
additional configurations, illustrating how the decoder gain,
the benefit of IDD, and the AFDM--OFDM performance gap vary
with the operating conditions.

\textit{Large delay spread and high mobility:}
Fig.~\ref{fig:bler_mcs5_tdla_500_300} considers MCS 5 under TDL-A with a terminal speed of 500 km/h and an RMS delay spread of 300 ns. The proposed decoder improves both AFDM and OFDM under cascaded LMMSE and IDD receivers, showing that its benefits persist under pronounced delay and Doppler dispersion. Under IDD, the $10^{-2}$ BLER threshold reductions are approximately 0.73 dB for AFDM and 1.29 dB for OFDM. The larger gain for OFDM brings the two proposed IDD receivers to similar performance. This result also illustrates that the gain from decoder improvement depends on the waveform, even under the same channel and receiver configuration.

\textit{Frequency selectivity at zero Doppler:}
Fig.~\ref{fig:bler_mcs9_tdlb_0_300} examines MCS 9 under TDL-B with zero terminal speed and an RMS delay spread of 300 ns. For OFDM, the LMMSE and IDD curves nearly coincide, indicating that detector feedback provides little additional benefit in this time-invariant channel. Nevertheless, the proposed decoder reduces the OFDM IDD threshold by approximately 2.89 dB, demonstrating substantial gains from decoder-side postprocessing even when iterative detection offers limited improvement. AFDM retains a lower threshold in this configuration, although the performance gap is reduced with the proposed decoder.

\textit{Short delay spread:}
Fig.~\ref{fig:bler_mcs9_tdld_500_30} considers MCS 9 under TDL-D with a terminal speed of 500 km/h and an RMS delay spread of 30 ns. The proposed decoder reduces the $10^{-2}$ BLER threshold by approximately 1 dB for both waveforms under IDD. The additional gain of IDD over cascaded LMMSE detection is comparatively modest, making decoder-side improvement the more prominent source of performance gain in this configuration. AFDM and OFDM exhibit similar BLER performance around the target threshold under both receiver architectures.

\textit{Higher-order modulation:}
Fig.~\ref{fig:bler_mcs13_tdle_250_100} evaluates the proposed decoder with 16-QAM using MCS 13 under TDL-E, with a terminal speed of 250 km/h and an RMS delay spread of 100 ns. The proposed decoder improves the BLER performance of both AFDM and OFDM, demonstrating its applicability beyond QPSK transmission. The threshold reductions are smaller than those observed in the QPSK configurations, while the additional gain from IDD remains limited. The two waveforms also exhibit similar performance around the $10^{-2}$ BLER target.

Taken together, Figs. \ref{fig:sim_bler}-\ref{fig:bler_mcs13_tdle_250_100} confirm that the proposed decoder improves short-block reliability across different delay--Doppler conditions and modulation orders. The additional benefit of detector feedback, however, varies with the channel profile and waveform, highlighting the distinct roles of decoder optimization and iterative detection.

\subsection{Waveform-Dependent Performance}
	
	\begin{figure*}[tp]
		\centering
		\includegraphics[width=0.8\textwidth]{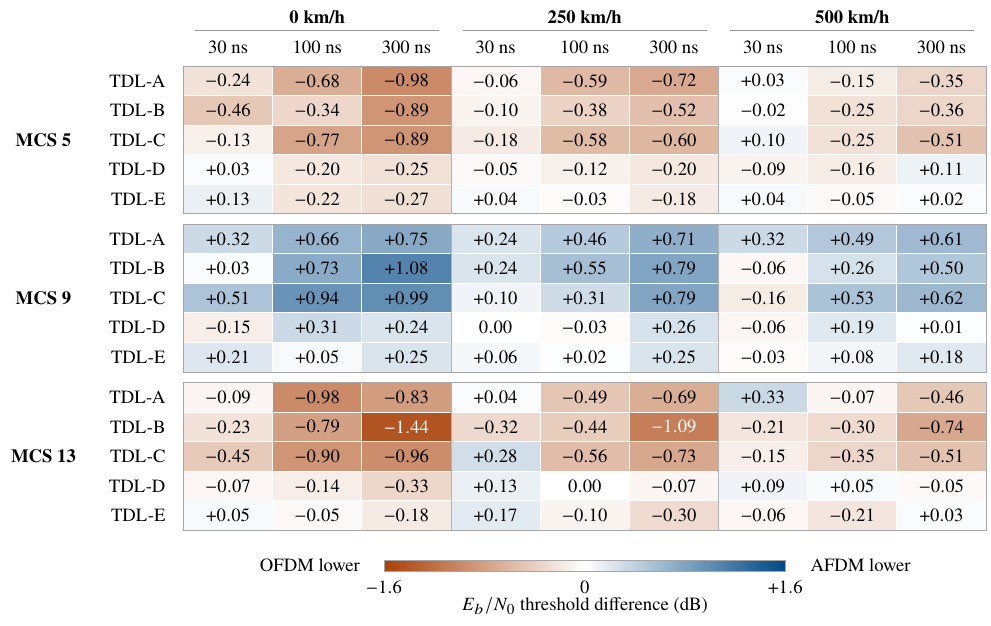}
		\caption{AFDM--OFDM gap at \(10^{-2}\) BLER using the same Dual-basis IDD.
			Cells show the OFDM threshold minus the AFDM threshold in dB for each
			MCS, TDL profile, speed, and RMS delay spread.}
		\label{fig:sim_gain_grid}
	\end{figure*}

Fig.~\ref{fig:sim_gain_grid} shows the differences between their $10^{-2}$ BLER thresholds over the 45 channel configurations for each MCS. The threshold difference is defined as $\gamma_{\mathrm{OFDM}}-\gamma_{\mathrm{AFDM}}$, where a positive value indicates an AFDM advantage. The waveform ranking varies with the coding configuration: OFDM generally achieves lower thresholds for MCS 5 and MCS 13, whereas AFDM performs better in 38 of the 45 MCS 9 configurations, with a mean advantage of 0.336 dB.

For MCS 9, the AFDM advantage is more pronounced under TDL-A through TDL-C, with profile-averaged gains ranging from 0.457 to 0.515 dB. In contrast, the corresponding gains under the line-of-sight (LoS) profiles TDL-D and TDL-E are only 0.085 and 0.119 dB, respectively. These results show that the relative performance of AFDM and OFDM depends on both the coding configuration and channel profile, rather than mobility alone. Neither waveform provides a consistent advantage across all considered short-block transmission scenarios.

\section{Conclusion}
\label{sec:conclusion}

This paper proposed a decoding scheme for short-block NR LDPC transmissions, combining stateful row-layered NMS decoding with conditional dual-basis list postprocessing. By exploiting final and historical soft reliabilities to generate additional candidates and evaluating them against CRC constraints and the original channel observation, the proposed scheme improves decoding reliability under both cascaded LMMSE and IDD receivers. Across the 135 configurations, it reduces the $10^{-2}$ BLER threshold in all 540 waveform, receiver, and scenario comparisons. The results further reveal that the decoding gain depends on the waveform and receiver architecture: OFDM generally benefits more from the proposed decoder, which can narrow or reverse the performance gaps observed with conventional flooding decoding. The relative performance of AFDM and OFDM also varies with the MCS and channel profile, with neither waveform consistently outperforming the other. These findings highlight the importance of decoder design in short-block transmission and show that waveform performance should be evaluated together with the detection and decoding architecture.

	\bibliographystyle{IEEEtran}
	\bibliography{bib/bibfile,bib/bg2_trans_extra}
\end{document}